\documentclass[journal]{IEEEtran}
\usepackage{amsmath,amssymb}
\usepackage{graphicx}
\usepackage{booktabs}
\usepackage{cite}
\usepackage{xcolor}
\usepackage[ruled,vlined,linesnumbered]{algorithm2e}

\usepackage{hyperref}
\hypersetup{
     colorlinks   = true,
     citecolor    = red,
     linkcolor    = red,
     urlcolor     = black
}

\usepackage{balance}

\usepackage{eso-pic}

\title{Morphing-Triggered Two-Timescale Hybrid Beamforming for Flexible Intelligent Metasurfaces}
\author{Thuan Van Le, Nguyen Cong Luong, Vo Nguyen Quoc Bao,~\IEEEmembership{Senior Member,~IEEE}, Ngo~Hoang~Tu,~\IEEEmembership{Member,~IEEE}, and Huy~T.~Nguyen, \IEEEmembership{Member, IEEE}\vspace{-0.5cm}
\thanks{Thuan Van Le is with the Faculty of Electrical and Electronic Engineering, Phenikaa School of Engineering, Phenikaa University, Hanoi 12116, Vietnam (e-mail: thuan.levan@phenikaa-uni.edu.vn).}
\thanks{Nguyen Cong Luong is with the Phenikaa School of Computing, Phenikaa University, Hanoi 12116, Vietnam (e-mail: luong.nguyencong@phenikaa-uni.edu.vn).}
\thanks{Vo Nguyen Quoc Bao, Ngo Hoang Tu, and Huy T. Nguyen are with the Faculty of Information Technology, Van Lang School of Technology, Van Lang University, Ho Chi Minh City 70000, Vietnam (e-mail: bao.vnq@vlu.edu.vn, tu.nh@vlu.edu.vn, huy.nt@vlu.edu.vn). (\textit{Corresponding author: Huy T. Nguyen.})}
}

\begin{document}
\maketitle

\AddToShipoutPictureBG*{%
  \AtPageUpperLeft{%
    \put(\LenToUnit{0.5\paperwidth},\LenToUnit{-1.2cm}){%
      \makebox[0pt]{\parbox{0.9\paperwidth}{\scriptsize\centering
        \copyright~2026 IEEE. Personal use of this material is permitted. Permission from IEEE must be obtained for all other uses, in any current or future media, including reprinting/republishing this material for advertising or promotional purposes, creating new collective works, for resale or redistribution to servers or lists, or reuse of any copyrighted component of this work in other works.}}}}}

\begin{abstract}
Shape changes in flexible intelligent metasurfaces (FIMs) consume
transmission time, so the geometry with the highest gross rate may not maximize
the delivered rate. We propose a causal two-timescale hybrid-beamforming
controller that combines a shape-conditioned radio-frequency (RF) library, fast
digital precoding, and an overhead-aware trigger with a
relative (dimensionless) margin. Each transition costs its mechanical
delay plus the effective channel state information (CSI) reacquisition
time. Against a fixed-period
schedule that is likewise given one validation-selected parameter, the scheme
gains 0.164~bit/s/Hz at 20~km/h over 3,000 paired trajectories (95\% confidence
interval: $[0.150,0.178]$). Omitting the overhead term instead costs
0.621~bit/s/Hz at high latency, delimiting the regime where a periodic schedule
is preferable.
\end{abstract}


\section{Introduction}\label{sec:intro}
Flexible intelligent metasurfaces (FIMs) add a mechanical degree of freedom to
programmable apertures: changing the geometry moves the elements and therefore
the spatial signatures seen by all users, so each shape induces a distinct
analog subspace for a transmitter with few radio-frequency (RF) chains. A
controller must select a shape and its stored RF precoder on a slow timescale
and adapt the digital precoder to effective channel state information (CSI) on
a fast one. Treating these decisions independently can waste the aperture gain
or the transmission time needed to obtain it.

Architecture and performance studies characterize shape-dependent propagation
\cite{11230243}, deformation has been optimized for point-to-point
multiple-input multiple-output (MIMO) and downlink multiuser multiple-input
single-output (MISO) transmission \cite{10922153,10850658}, statistical-CSI
designs show that shape decisions need not rely on instantaneous full-array CSI
\cite{11318876}, and shape-guided adaptive programming shows that flexible
apertures can be sensed and reconfigured in hardware~\cite{li2025hardware}.
FIMs are also being optimized for multi-target
sensing~\cite{teng2025sensing} and for integrated sensing and
communications~\cite{teng2026isac}. Such studies optimize the shape for the
performance available after a geometry has been selected, treating the
morphing itself as instantaneous and free, and therefore do not determine when
the surface should stay put.

Movable-antenna designs incorporate movement delay, energy, or trajectory
constraints \cite{11082461,11130638,11237029}, and two-timescale methods
separate slowly varying surface parameters from fast channel estimation
\cite{9400843}. Whole-surface FIM morphing differs: a transition occurs between
two distributed deformation codewords, its duration depends on their geometric
distance, and the destination shape activates a different RF precoder, so
neither a position-update rule for a single antenna nor a slow electronic
surface update applies directly. To the best of our knowledge, existing
FIM shape-selection studies do not jointly charge pair-dependent mechanical and
CSI-reacquisition costs within a causal shape-selection rule.

This work makes three contributions. First, it formulates a sequential
delivered-rate objective for codebook-based FIM morphing in which every
transition incurs its pair-dependent mechanical delay plus the effective CSI
reacquisition time. Second, it proposes morphing-triggered two-timescale hybrid
beamforming with a relative (dimensionless) stability margin, so that a
single validation-selected fraction is used at every tested speed,
mechanical latency, and signal-to-noise ratio (SNR) without per-point retuning. The rule yields
closed-form thresholds on the candidate rate and on the epoch duration.
Third, it evaluates the controller against a fixed-period schedule given
the same single validation-selected parameter, a schedule retuned per operating
point, and a latency-blind trigger, isolating the latency term from periodic
refreshing and delimiting the high-latency regime in which a periodic schedule
is preferable.

\section{System Model and Problem Formulation}\label{sec:system}
Consider an FIM with a nominal $N_x\times N_y$ rectangular layout of $N=N_xN_y$
elements, connected to $N_{\mathrm{RF}}$ RF chains and serving
$K\leq N_{\mathrm{RF}}$ single-antenna users. Element $n$ has known in-plane
coordinates $(x_n,y_n)$. The FIM can assume $Q$ admissible shapes
$q\in\mathcal Q\triangleq\{1,\ldots,Q\}$ with normal displacements
$\mathbf z_q=[z_{q,1},\ldots,z_{q,N}]^T=\mathbf B\boldsymbol\alpha_q$,
$\|\mathbf z_q\|_\infty\leq z_{\max}$, where $\mathbf B\in\mathbb R^{N\times r}$
is a fixed modal basis of $r$ smooth deformation modes with zero spatial mean
and $\boldsymbol\alpha_q\in\mathbb R^r$ holds the coefficients of shape $q$.
With normalized in-plane coordinates $(\bar x_n,\bar y_n)\in[-1,1]^2$, the
$r=6$ modes are the two tilts $\bar x_n$ and $\bar y_n$, the bowl $\bar
x_n^2+\bar y_n^2$, the saddle $\bar x_n^2-\bar y_n^2$, the twist $\bar x_n\bar
y_n$, and the ripple $\cos(\pi\bar x_n)\cos(\pi\bar y_n)$, each centered to zero
spatial mean across the $N$ elements and scaled to unit peak. The $Q=16$
codebook consists of the rigid shape ($q=1$, $\boldsymbol\alpha_1=\mathbf 0$),
the twelve shapes $\pm\mathbf e_i$ that excite one mode with either sign, where
$\mathbf e_i$ is the $i$th column of the identity matrix, and three random unit
directions in $\mathbb R^6$ (seed 20260814), each rejected if its absolute
cosine with an existing direction exceeds 0.985. For each non-rigid shape,
$\boldsymbol\alpha_q$ is scaled so that $\|\mathbf z_q\|_\infty=z_{\max}$;
in mm, this gives $\boldsymbol\alpha_q=\pm z_{\max}\mathbf e_i$ with
$z_{\max}=2.141$ for the single-mode shapes and
$[0.585,0.433,-0.855,-0.107,0.041,-0.309]^T$,
$[-0.832,0.092,0.471,0.131,0.639,-1.049]^T$, and
$[1.205,0.088,-0.313,0.098,0.177,0.985]^T$ for the three random shapes.
Under shape $q$, element $n$ sits at $\mathbf p_n(q)=[x_n,y_n,z_{q,n}]^T$ and,
for a unit departure direction $\boldsymbol\nu=[\nu_x,\nu_y,\nu_z]^T$, the
normalized array response at wavelength $\lambda$ is given by
\begin{equation}
 [\mathbf{a}(\boldsymbol{\nu};\mathbf{z}_q)]_n=N^{-1/2}
 e^{-j(2\pi/\lambda)\boldsymbol{\nu}^T[x_n,y_n,z_{q,n}]^T}.
 \label{eq:array}
\end{equation}

At the start of epoch $\ell$, the causal long-term state $s_\ell$ contains
current user locations, large-scale path gains, and path-direction statistics.
Users move along straight lines with random headings at a common speed
$v$, the ``user speed'' of the figures, and reverse their heading on reaching
the inner or outer radius of the cell. One slow epoch lasts
$T_{\mathrm{ep}}=0.5$~s, so $s_\ell$ changes between epochs through the
displacement $vT_{\mathrm{ep}}$. Conditioned on $s_\ell$, small-scale gains
evolve across $B_c$ fast blocks, and in fast block $b\in\{1,\ldots,B_c\}$ of
epoch $\ell$ the $L_p$-path channel vector to user $k$ is
\begin{equation}
\mathbf h_{k,\ell,b}(q)
=
\sqrt{{N}/{L_p}}
\sum\nolimits_{p=1}^{L_p}
\beta_{k,p,\ell,b}
\mathbf a(\boldsymbol\nu_{k,p,\ell};\mathbf z_q),
\label{eq:channel}
\end{equation}
where the circularly symmetric complex path gain $\beta_{k,p,\ell,b}$ has
variance set by the large-scale gain in $s_\ell$ and evolves as correlated block
fading \cite{tse2005fundamentals}, and
$\mathbf{H}_{\ell,b}(q)\in\mathbb{C}^{K\times N}$ stacks
$[\mathbf{h}_{k,\ell,b}(q)]^H$ as rows. A common normal offset $\bar z$ of
all elements multiplies \eqref{eq:array} by the element-independent phase
$e^{-j(2\pi/\lambda)\nu_z\bar z}$, which the circularly symmetric
$\beta_{k,p,\ell,b}$ absorbs, so it leaves the channel statistics and every
expected rate unchanged. The zero-mean modes of $\mathbf B$ therefore exclude
only this rigid translation, which would only consume displacement range and
actuation time.

Shape $q$ retrieves a stored constant-modulus
$\mathbf{F}_{\mathrm{RF},q}\in\mathbb{C}^{N\times N_{\mathrm{RF}}}$, as in a
fully connected hybrid architecture \cite{6717211,6847111}. With total transmit
power $P_t$, noise variance $\sigma_n^2$, and effective channel
$\widetilde{\mathbf{H}}_{\ell,b}(q)=\mathbf{H}_{\ell,b}(q)\mathbf{F}_{\mathrm{RF},q}$,
the unnormalized digital regularized zero-forcing (RZF) precoder is
\begin{equation}
 \widetilde{\mathbf{F}}_{\mathrm{BB},\ell,b}(q)=\widetilde{\mathbf{H}}_{\ell,b}(q)^H
 (\widetilde{\mathbf{H}}_{\ell,b}(q)\widetilde{\mathbf{H}}_{\ell,b}(q)^H+
 K\sigma_n^2\mathbf{I}_K/P_t)^{-1},
 \label{eq:rzf}
\end{equation}
which is scaled by
$\sqrt{P_t}/\|\mathbf{F}_{\mathrm{RF},q}\widetilde{\mathbf{F}}_{\mathrm{BB},\ell,b}(q)\|_F$
to give $\mathbf{F}_{\mathrm{BB},\ell,b}(q)$, so that
$\|\mathbf{F}_{\mathrm{RF},q}\mathbf{F}_{\mathrm{BB},\ell,b}(q)\|_F^2=P_t$.
With $\mathbf{f}_{k,\ell,b}(q)$ the $k$th column of
$\mathbf{F}_{\mathrm{RF},q}\mathbf{F}_{\mathrm{BB},\ell,b}(q)$, the
signal-to-interference-plus-noise ratio of user $k$ is
\begin{align}
    \gamma_{k,\ell,b}(q)=\frac{|\mathbf{h}_{k,\ell,b}^H(q)\mathbf{f}_{k,\ell,b}(q)|^2}
 {\sum_{j\ne k}|\mathbf{h}_{k,\ell,b}^H(q)\mathbf{f}_{j,\ell,b}(q)|^2+\sigma_n^2},
\end{align}
and the gross epoch rate is
\begin{align}
  \bar R_\ell(q)&=B_c^{-1}\sum\nolimits_{b=1}^{B_c}\sum\nolimits_{k=1}^K
 \log_2(1+\gamma_{k,\ell,b}(q)).
 \label{eq:gross}
\end{align}

A transition from $q'$ to $q\ne q'$ incurs the mechanical delay
$T_{\mathrm{fix}}+d_z(q',q)/v_{\mathrm{act}}$, where $T_{\mathrm{fix}}$
is the fixed setup time, $v_{\mathrm{act}}$ is the effective morphing speed,
and $d_z(q',q)=N^{-1/2}\|\mathbf z_q-\mathbf z_{q'}\|_2$ is the
root-mean-square deformation distance. The destination shape activates a
different stored analog precoder, so the $K\times N_{\mathrm{RF}}$ effective
channel must be re-estimated before RZF is recomputed: the $N_{\mathrm{RF}}$
downlink pilots, the feedback of $KN_{\mathrm{RF}}$ coefficients, and the
turnaround occupy $T_{\mathrm{csi}}$. The normalized transition overhead is
\begin{equation}
 \delta_m(q',q)=\big[{T_{\mathrm{fix}}+d_z(q',q)/v_{\mathrm{act}}
 +T_{\mathrm{csi}}}\big ]/{T_{\mathrm{ep}}},
 \label{eq:delay}
\end{equation}
where $\delta_m(q,q)=0$. Staying costs nothing beyond the regular pilots
that track the effective channel within an epoch, excluded identically for
every method. For the latency sweep,
$c\triangleq\operatorname{median}_{q'\ne q}
\{[T_{\mathrm{fix}}+d_z(q',q)/v_{\mathrm{act}}]/T_{\mathrm{ep}}\}$
denotes the median normalized mechanical delay. With
$T_{\mathrm{ep}}=0.5$~s, $c=0.05$ corresponds to $T_{\mathrm{fix}}=7.7$~ms and
pair-dependent transitions of 15.1--38.6~ms (median 25~ms) for peak
displacements $z_{\max}=0.2\lambda\approx2.1$~mm and $d_z\le2.8$~mm, i.e.,
$v_{\mathrm{act}}\approx91$~mm/s. Sweeping $c$ scales $T_{\mathrm{fix}}$ and
$1/v_{\mathrm{act}}$ by the same factor, so $c=0.2$ corresponds to a median of
100~ms. The CSI part $\delta_{\mathrm{csi}}=T_{\mathrm{csi}}/T_{\mathrm{ep}}$
adds to every off-diagonal entry before clipping to $[0,1]$.

Let $q_\ell\in\mathcal Q$ denote the shape selected in epoch $\ell$, with $q_0$
preconfigured before the measured horizon. Its delivered rate is
$[1-\delta_m(q_{\ell-1},q_\ell)]^+\bar R_\ell(q_\ell)$, where
$[x]^+\triangleq\max\{x,0\}$, and over $L_e$ slow epochs the objective is
\begin{equation}
\max_{q_1,\ldots,q_{L_e}\in\mathcal Q}
\frac{1}{L_e}\sum\nolimits_{\ell=1}^{L_e}
[1-\delta_m(q_{\ell-1},q_\ell)]^+
\bar R_\ell(q_\ell).
\label{eq:objective}
\end{equation}
Every policy except the rigid baseline activates the same
validation-selected $q_0$ before the first epoch, so no initialization
transition is charged.

\section{Proposed Morphing-Triggered Two-Timescale Hybrid Beamforming}\label{sec:proposed}

\subsection{Offline shape-conditioned RF library}\label{sec:library}
Each shape receives its analog precoder once, offline. For shape $q$, the
aggregate transmit covariance
$\mathbf{R}_q=\sum_k\mathbb{E}[\mathbf{h}_{k,\ell,b}(q)\mathbf{h}_{k,\ell,b}^H(q)]$
is estimated as the sample average over $500$ independent long-term states
drawn from the same distribution as the test users, one fast block each. The
phases of its $N_{\mathrm{RF}}$ dominant eigenvectors, projected onto the
$2^{b_\phi}$-point grid of $b_\phi$-bit phase shifters, give a constant-modulus
initializer. One discrete coordinate sweep then visits every entry of
$\mathbf F_{\mathrm{RF},q}$ and keeps a phase change only if it increases the
log-determinant surrogate
$\log\det(\mathbf{I}+\gamma_{\mathrm s}
\mathbf{F}_{\mathrm{RF},q}^H\mathbf{R}_q\mathbf{F}_{\mathrm{RF},q})$, a smooth
proxy for the multiuser rate, where the surrogate SNR $\gamma_{\mathrm s}=10$ is in linear scale (10~dB). Codebook and library
are frozen before policy validation. Storage is $QNN_{\mathrm{RF}}b_\phi$
bits (1.5~kB in Section~\ref{sec:results}), and retrieval
on a transition is a table read. A displacement error $\epsilon$ rotates the
phase of \eqref{eq:array} by up to $2\pi\epsilon/\lambda$, so the stored
precoder stays matched while $\epsilon\ll\lambda/(2\pi)\approx1.7$~mm. Under the
evaluated independent Gaussian element-error model (standard deviation up to
1~mm, $\approx0.09\lambda$), the observed 95\% upper bound on the rate gap to a
library rebuilt for the actual geometry is 0.3\%, and larger or correlated
errors call for shape sensing \cite{li2025hardware} or calibration.

\subsection{Causal gross-rate prediction}\label{sec:predictor}
At epoch $\ell$, the predictor draws $N_{\mathrm{pred}}$ channel
realizations synthesized from the long-term state $s_\ell$ alone, hereafter
``virtual snapshots''. Within a draw, all $Q$ shapes share the same path
realization, so candidates differ only through the geometry in
\eqref{eq:array}. With $N_{\mathrm{pred}}=5$, sharing the draws lowers the
median standard error of the predicted gain of the best shape over the
preconfigured one from 11.8\% of the rate, for independent draws, to 4.5\%.
Evaluating \eqref{eq:rzf} and \eqref{eq:gross} on each draw gives
\begin{equation}
 \widehat R_\ell(q)=\frac{1}{N_{\mathrm{pred}}}
 \sum\nolimits_{u=1}^{N_{\mathrm{pred}}}R_\ell^{(u)}(q).
 \label{eq:predictor}
\end{equation}
Each $u$ is one snapshot rather than an average over future blocks, so
$\widehat R_\ell$ serves as a noisy ranking statistic.

\subsection{Latency-aware trigger with a relative margin}\label{sec:trigger}
For the current shape $q^-$, the predicted delivered utility is
\begin{equation}
\widehat U_\ell(q\mid q^-)
=
[1-\delta_m(q^-,q)]^+\widehat R_\ell(q).
 \label{eq:utility}
\end{equation}
Among the maximizers of \eqref{eq:utility}, the rule retains $q^-$ if possible
and otherwise takes the smallest index, which prevents cost-free chattering
between tied shapes. If the resulting $q^{\mathrm c}$ differs from $q^-$, the
surface morphs only when the candidate beats staying by a margin proportional to
the current predicted rate
\begin{equation}
 \widehat U_\ell(q^{\mathrm c}\mid q^-)>(1+\tau_r)\widehat R_\ell(q^-),
 \ \tau_r\geq0.
 \label{eq:trigger}
\end{equation}
The absolute-margin counterpart is
$\widehat U_\ell(q^c\mid q^-)>\widehat R_\ell(q^-)+\tau_h$, with $\tau_h\geq0$
fixed in bit/s/Hz. The dimensionless
$\tau_r$ is a guard margin against switches based on small predicted-rate
differences. With $N_{\mathrm{pred}}=5$, the median relative standard error is
7.6\% for a predicted rate and 3.2\% for the gain between the best and
runner-up shapes, whereas the median predicted gains over the runner-up and
preconfigured shapes are 1.5\% and 6.0\%. The validation-selected $\tau_r=0.03$
is comparable to this uncertainty but is not a statistical guarantee, and a
transition must also repay its pair-dependent delay through
\eqref{eq:trigger}.

\textbf{Remark 1 (scale invariance).}
Scaling all predicted rates by $\kappa>0$ leaves \eqref{eq:trigger} unchanged,
while $\tau_h$ must scale by $\kappa$.

\textbf{Proposition 1.} For $q\ne q^-$ and $\delta_m(q^-,q)<1$, candidate
$q$ passes \eqref{eq:trigger} if and only if
\begin{equation}
\widehat R_\ell(q)
>
\frac{(1+\tau_r)\widehat R_\ell(q^-)}
{1-\delta_m(q^-,q)}.
 \label{eq:threshold}
\end{equation}
If the denominator in \eqref{eq:breakeven} below is positive,
\eqref{eq:threshold} is equivalent to a break-even condition, which
requires the epoch to last long enough for the predicted gain to repay the
transition:
\begin{equation}
T_{\mathrm{ep}}
>
\frac{
\widehat R_\ell(q)
[T_{\mathrm{fix}}+d_z(q^-,q)/v_{\mathrm{act}}+T_{\mathrm{csi}}]
}{
\widehat R_\ell(q)-(1+\tau_r)\widehat R_\ell(q^-)
}.
 \label{eq:breakeven}
\end{equation}
Both follow from \eqref{eq:utility}, \eqref{eq:trigger}, and \eqref{eq:delay}.
A candidate must beat the incumbent by
$(1+\tau_r)/(1-\delta_m)$, which grows with geometric distance and is at least
$(1+\tau_r)/(1-\delta_{\mathrm{csi}})$, since every
transition repays its CSI reacquisition. Removing $[1-\delta_m]^+$
from \eqref{eq:utility} with the same margin and tie rule gives the
Latency-Blind Trigger, which pays the overhead without anticipating it.

\begin{algorithm}[t]
\footnotesize
\caption{Morphing-triggered two-timescale hybrid beamforming}
\label{alg:controller}
\KwIn{$\mathcal Q$, modal basis $\mathbf B$,
$N_{\mathrm{pred}}$, $B_c$, $\tau_r$, preconfigured $q_0$}
\KwOut{Shapes $q_{1:L_e}$ and hybrid precoders}
Construct $\{\mathbf z_q\}$ and shape-conditioned
$\{\mathbf F_{\mathrm{RF},q}\}$ from independent offline states\;
Set $q^-\leftarrow q_0$ before the measured horizon\;
\For{$\ell\leftarrow1$ \KwTo $L_e$}{
  Observe $s_\ell$, draw $N_{\mathrm{pred}}$ virtual snapshots shared
  by all $q$, and form $\widehat R_\ell(q)$ via RZF\;
  Form $\widehat U_\ell(q\mid q^-)$, its maximizing set $\mathcal M$, and
  $q^{\mathrm c}\leftarrow q^-$ if $q^-\in\mathcal M$, else $\min\mathcal M$\;
  \eIf{\upshape $q^{\mathrm c}\ne q^-$ and
  $\widehat U_\ell(q^{\mathrm c}\mid q^-)>
  (1+\tau_r)\widehat R_\ell(q^-)$}{
    $q_\ell\leftarrow q^{\mathrm c}$\ and charge $\delta_m(q^-,q_\ell)$\;
  }{
    $q_\ell\leftarrow q^-$ and charge zero transition delay\;
  }
  Retrieve $\mathbf F_{\mathrm{RF},q_\ell}$; in each fast block, estimate
  $\widetilde{\mathbf H}_{\ell,b}(q_\ell)$ and compute
  $\mathbf F_{\mathrm{BB},\ell,b}(q_\ell)$\;
  Deliver the fraction $[1-\delta_m(q^-,q_\ell)]^+$; $q^-\leftarrow q_\ell$\;
}
\end{algorithm}

\subsection{Complexity and runtime}\label{sec:complexity}
With one snapshot per draw, the slow timescale costs
\begin{equation}
 \mathcal O\big(QN_{\mathrm{pred}}[KL_pN+KNN_{\mathrm{RF}}+K^3]\big)+
 \mathcal O(Q),
 \label{eq:slowcost}
\end{equation}
per epoch, where the second term is the trigger comparison, and the fast
timescale adds $\mathcal O(B_c[KNN_{\mathrm{RF}}+K^3])$ per epoch, identically
for every policy. In single-threaded MATLAB on an Intel Core i9-14900K
CPU, the 90th-percentile runtimes are 15~ms (3\% of
$T_{\mathrm{ep}}=500$~ms) for one prediction with
$N_{\mathrm{pred}}=5$ and 0.05~ms for the trigger comparison. Prediction is assumed to run while the current
shape transmits and is not charged to the delivered rate.
A schedule with $P=10$ predicts only at refresh epochs, averaging 1.5~ms per epoch.

\section{Numerical Results}\label{sec:results}
We use $N_x=N_y=8$ ($N=64$), $N_{\mathrm{RF}}=K=4$, $L_p=4$, $Q=16$,
$r=6$, $z_{\max}=0.2\lambda$ at 28~GHz, $b_\phi=3$,
$N_{\mathrm{pred}}=5$, 20 slow epochs, and $B_c=5$. The aperture is
horizontal at 10~m with half-wavelength spacing, and users at 1.5~m start in a
$120^\circ$ sector at 20--100~m, with path-loss exponent 2.2, 3~dB shadowing,
and $5^\circ$ angular spread. Large-scale gains are normalized by their median
over users, so the SNR $P_t/\sigma_n^2$ refers to the median user, and
consecutive fast blocks are fading samples correlated by 0.95 at every speed.
Causal policies never observe them before choosing a shape, so this correlation
does not affect their mean rates. Unless swept, the SNR is 10~dB, the speed is
3~km/h, and $c=0.05$. Every transition also incurs
$\delta_{\mathrm{csi}}=0.01$, i.e., $T_{\mathrm{csi}}=5$~ms,
one twentieth of a fast block. Each latency and SNR point uses 1,000 paired
trajectories and each mobility point 3,000, with disjoint seeds for training,
validation, and test. Paired 95\% confidence intervals (CIs) come from
trajectory-level differences, and a paired difference is called
\emph{significant} when its 95\% CI excludes zero. All tunable parameters are
selected under the same total-overhead model on validation data only. The
mean over the eleven latency and seven speed validation points is
maximized by $\tau_r=0.03$, which exceeds its runner-up by
0.0012~bit/s/Hz, and the same validation selects $P$.

All methods share the RF library and the RZF update. ``Rigid HB" (hybrid beamforming) holds $q=1$,
and ``Fixed FIM" holds the shape with the largest validation delivered rate,
which is also $q_0$. Neither morphs. ``Periodic (fixed $P$)" moves to the shape with the largest predicted
gross rate \eqref{eq:predictor} every $P$ epochs and, like the trigger, has one
validation-selected parameter, the period $P=10$ chosen once across all
validation operating points. The stronger retuned periodic baseline re-selects
its period per validation operating point, from 20 to 3 as speed increases. The ``Latency-Blind Trigger" omits $[1-\delta_m]^+$ from
\eqref{eq:utility}, and the noncausal ``Zero-Cost Oracle" picks the
realized-rate maximizer without actuation loss.

\begin{figure}[t]
\centering
\includegraphics[width=.68\linewidth]{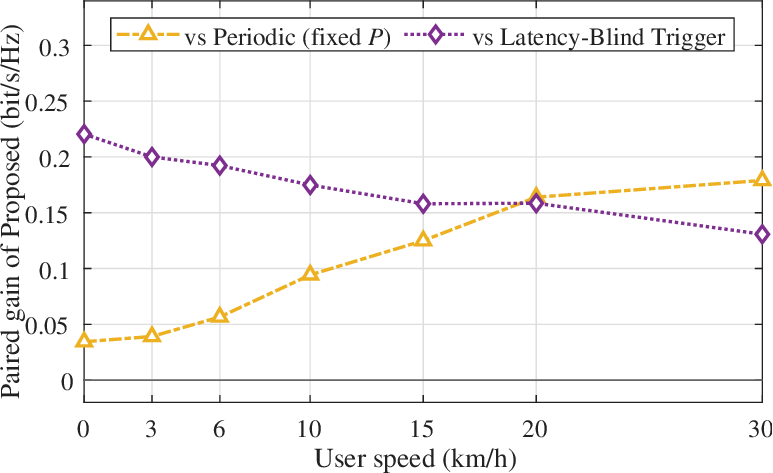}
\caption{Paired trajectory-level gain of the proposed trigger versus user speed
at $c=0.05$, against the two baselines whose design parameter is held fixed
across the sweep (3,000 common trajectories per marker, CIs in the text).}
\label{fig:gain}
\end{figure}

In Fig.~\ref{fig:gain}, the paired gain over the
fixed-period schedule is significant at every tested
speed, with a CI lower bound of 0.020~bit/s/Hz even at 0~km/h, and grows with
mobility to 0.164~bit/s/Hz ($[0.150,0.178]$, 1.50\%) at 20~km/h and
0.179~bit/s/Hz ($[0.166,0.192]$, 1.70\%) at 30~km/h. Against the Latency-Blind
Trigger, the gain is 0.159~bit/s/Hz ($[0.149,0.168]$) at 20~km/h. Against the
retuned schedule, it is 0.093~bit/s/Hz ($[0.082,0.104]$) at 20~km/h and stays
significant from 3~km/h upward, so per-point retuning recovers roughly
half of the deficit without closing it.

\begin{table}[t]
\centering
\caption{Paired difference against Periodic (fixed $P$) versus SNR
(bit/s/Hz, 3~km/h, $c=0.05$, 1,000 common trajectories per point).}
\label{tab:snr}
\scriptsize
\begin{tabular}{rcc}
\toprule
SNR (dB) & Absolute margin & Relative margin \\
\midrule
$-10$ & $-0.054\,[-0.061,-0.048]$ & $-0.019\,[-0.024,-0.014]$ \\
$-5$ & $-0.045\,[-0.053,-0.037]$ & $-0.030\,[-0.037,-0.022]$ \\
$+0$ & $-0.008\,[-0.020,+0.004]$ & $-0.008\,[-0.019,+0.004]$ \\
$+5$ & $+0.012\,[-0.004,+0.028]$ & $+0.005\,[-0.011,+0.021]$ \\
$+10$ & $-0.001\,[-0.026,+0.024]$ & $-0.000\,[-0.025,+0.025]$ \\
$+15$ & $+0.008\,[-0.031,+0.046]$ & $+0.047\,[+0.009,+0.086]$ \\
$+20$ & $-0.043\,[-0.096,+0.010]$ & $+0.010\,[-0.042,+0.062]$ \\
\bottomrule
\end{tabular}
\end{table}

\begin{figure}[t]
\centering
\includegraphics[width=.68\linewidth]{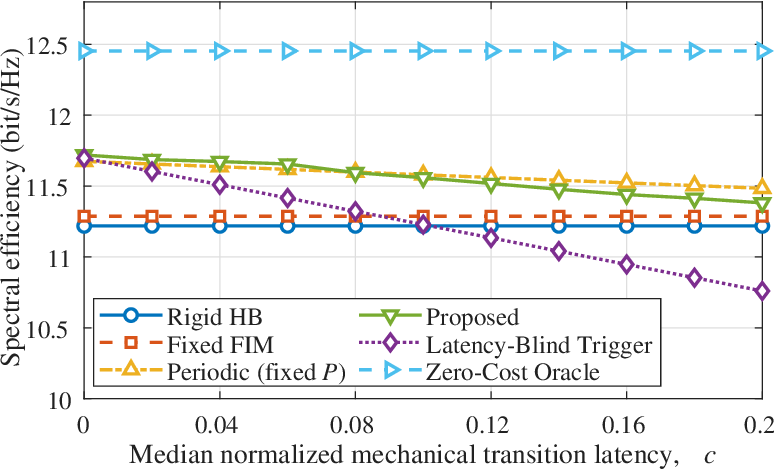}
\caption{Delivered sum spectral efficiency versus median normalized mechanical
transition latency at 3~km/h. Every transition also incurs $\delta_{\mathrm{csi}}$.}
\label{fig:latency}
\end{figure}

Table~\ref{tab:snr} isolates the margin definition. The absolute margin
loses significantly to the schedule at two of the seven SNR points, by up to
0.054~bit/s/Hz. With the relative margin,
significant losses persist at two low-SNR points, but the largest
loss falls to 0.030~bit/s/Hz and 15~dB becomes a significant gain of
0.047~bit/s/Hz. In mobility the two margins are indistinguishable
($[-0.0011,0.0096]$~bit/s/Hz at 20~km/h), whereas in the latency sweep of
Fig.~\ref{fig:latency} the absolute margin is ahead by up to 0.028~bit/s/Hz
($[0.016,0.039]$ at $c=0.08$).

In Fig.~\ref{fig:latency}, the gain over the fixed-period schedule remains significant
through $c=0.06$, where it is 0.038~bit/s/Hz ($[0.012,0.064]$). At $c=0.08$ and
$c=0.10$ the difference is not significant ($[-0.032,0.024]$ at
$c=0.08$), and from $c=0.12$ onward the ordering reverses, reaching
0.103~bit/s/Hz ($[0.065,0.141]$) in the schedule's favor at $c=0.20$. There, the
trigger still beats its latency-blind ablation by 0.621~bit/s/Hz
($[0.569,0.673]$), six times the schedule's advantage.

\begin{figure}[t]
\centering
\includegraphics[width=.68\linewidth]{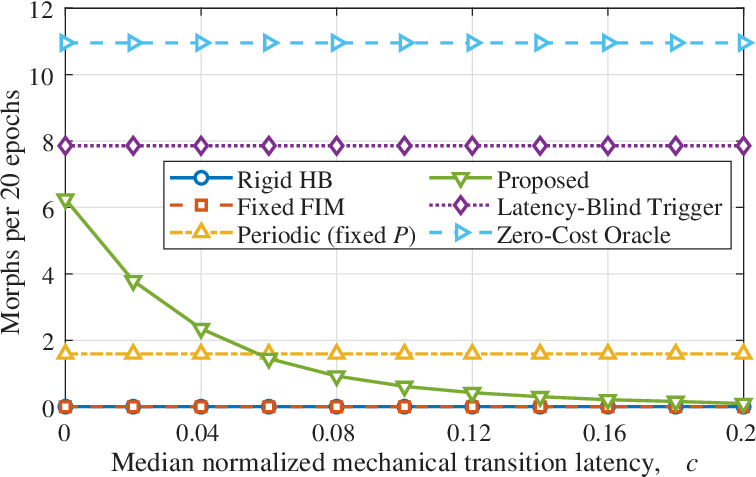}
\caption{Mean morphs per 20 epochs versus transition latency under the same
paired trajectories and method set as Fig.~\ref{fig:latency}.}
\label{fig:morphs}
\vspace{-0.25cm}
\end{figure}

Fig.~\ref{fig:morphs} shows the mechanism: without retuning, the trigger
reduces its actuation from 6.25 to 0.094 morphs per 20 epochs as $c$ grows,
whereas the schedule and the Latency-Blind Trigger keep actuating at a fixed
rate, which is why the latency-blind curve in Fig.~\ref{fig:latency} degrades
almost linearly. The reversal follows from the one-epoch horizon of
\eqref{eq:trigger}: once a transition forfeits about a tenth of an epoch, a gain
of a few percent cannot repay it within that epoch, so the trigger almost stops
morphing, whereas the schedule keeps each new shape for $P$ epochs. Slow
actuators thus call for multi-epoch planning.

\begin{figure}[t]
\centering
\includegraphics[width=.68\linewidth]{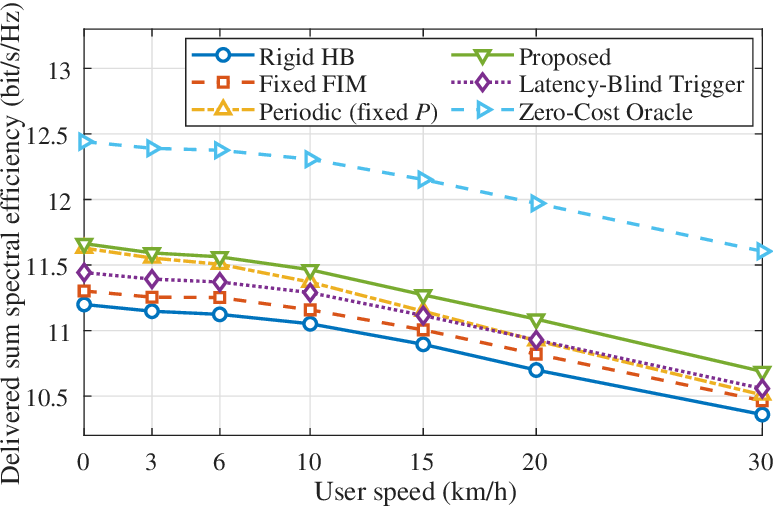}
\caption{Delivered sum spectral efficiency versus user speed at $c=0.05$. Each marker
averages 3,000 trajectories.}
\label{fig:speed}
\end{figure}

In Fig.~\ref{fig:speed}, the trigger is the highest causal curve at every
speed, 0.388~bit/s/Hz above Rigid HB at 20~km/h, where the Zero-Cost
Oracle leads Fixed FIM by 1.151~bit/s/Hz.

\begin{table}[t]
\centering
\caption{Sensitivity at 20~km/h, $c=0.05$: paired gain over Periodic with
the listed $P$ (bit/s/Hz). Margin rows replay the 3,000 test trajectories.
Design rows use 300 new ones, $\tau_r$ and $P$ re-selected on validation.
Reference: $Q=16$, $r=6$, $N_{\mathrm{pred}}=5$.}
\label{tab:sens}
\scriptsize
\setlength{\tabcolsep}{3pt}
\begin{tabular}{lcccc}
\toprule
Setting & $\tau_r$ & $P$ & Gain [95\% CI] & Morphs \\
\midrule
\multicolumn{5}{l}{\emph{Margin: 3,000 trajectories, $P$ fixed}} \\
Reference & 0 & 10 & $+0.140\,[+0.126,+0.154]$ & 5.09 \\
Reference & 0.03 & 10 & $+0.164\,[+0.150,+0.178]$ & 2.98 \\
Reference & 0.05 & 10 & $+0.147\,[+0.132,+0.161]$ & 2.11 \\
\midrule
\multicolumn{5}{l}{\emph{Design: 300 trajectories, $\tau_r$ and $P$ re-selected}} \\
Reference & 0.03 & 5 & $+0.082\,[+0.045,+0.118]$ & 2.98 \\
$Q=8$ & 0.03 & 5 & $+0.075\,[+0.042,+0.108]$ & 2.40 \\
$Q=32$ & 0.03 & 5 & $+0.084\,[+0.046,+0.122]$ & 3.51 \\
$r=2$ & 0.015 & 5 & $+0.064\,[+0.024,+0.104]$ & 4.42 \\
$r=4$ & 0.02 & 5 & $+0.099\,[+0.064,+0.134]$ & 3.60 \\
$N_{\mathrm{pred}}=1$ & 0.05 & 10 & $+0.023\,[-0.024,+0.070]$ & 7.84 \\
$N_{\mathrm{pred}}=20$ & 0 & 3 & $+0.039\,[+0.012,+0.066]$ & 2.44 \\
\bottomrule
\end{tabular}
\end{table}

In Table~\ref{tab:sens}, over the margin
grid $\{0,0.005,\allowbreak0.01,\allowbreak0.015,\allowbreak0.02,\allowbreak0.03,\allowbreak0.05\}$ fixed before validation, the gain
over the fixed-period schedule at 20~km/h lies between 0.140 and
0.164~bit/s/Hz, while the actuation rate falls from 5.09 to 2.11 morphs per 20
epochs. At all 25 reported test operating points, the validation-selected
$\tau_r=0.03$ is within 0.043~bit/s/Hz (0.72\%) of the retrospectively best
evaluated margin. Design rows re-select $P$
at 20~km/h alone, like the retuned schedule. Growing $Q$ from 8 to 32 widens the
gap between the Zero-Cost Oracle and Fixed FIM from 0.94 to 1.27~bit/s/Hz,
whereas the two tilts alone ($r=2$), which a rigid panel on a mount tilting
by up to $6.5^\circ$ would approximately realize, lower the oracle rate
by only 0.005~bit/s/Hz. The gain stays significant for every $Q$ and $r$.
Codebooks of $Q=16$ shapes, built by the rule of
Section~\ref{sec:system} from the first $r$ modes, were compared on 3,000
further paired test trajectories at 20~km/h, with
$\tau_r$, $P$, and $q_0$ re-selected on validation per codebook. The $r=4$
trigger (tilts, bowl, and saddle) delivers 0.070~bit/s/Hz ($[0.056,0.084]$,
0.6\%) more than the tilt-only one with 3.45 instead of 4.17 morphs per 20
epochs, and their Fixed FIM rates already differ by 0.049~bit/s/Hz.
The six-mode trigger is
not significantly different from the tilt-only one ($[-0.014,0.018]$) but
needs only 2.90 morphs. At
3~km/h, the $r=4$ gain is 0.079~bit/s/Hz ($[0.059,0.099]$). Deformation beyond tilting thus raises the delivered
rate for the $r=4$ codebook only and reduces actuation for both. Rule
\eqref{eq:trigger} depends on the actuator only through $\delta_m$, so it
applies equally to a tilting rigid array. With $N_{\mathrm{pred}}=20$, the
Spearman rank correlation between predicted and realized shape rates at 3~km/h
rises from 0.343 to 0.420, and the probability that the predicted best shape is
the realized best from 0.243 to 0.285. The trigger's rate then rises by
0.10~bit/s/Hz and validation selects $\tau_r=0$, but the schedule, which uses
the same predictor, gains more, so the advantage narrows to 0.039~bit/s/Hz. A
single snapshot gives no significant advantage. A separate
300-trajectory comparison at 3~km/h, with $\tau_r$ and $P$ re-selected on
validation, gives +0.016~bit/s/Hz
($[-0.031,+0.064]$) for the reference design, no significant difference for
$N_{\mathrm{pred}}=20$, and a significant loss of 0.108~bit/s/Hz for
$N_{\mathrm{pred}}=1$.

Re-selecting $\tau_r$ and $P$ by validation at each
$\delta_{\mathrm{csi}}$ from 0 to 0.2, with a zero margin
at the three largest overheads, where the CSI term of \eqref{eq:threshold}
alone demands a gain above 5\%, keeps the 20~km/h gain over the
schedule significant up to
$\delta_{\mathrm{csi}}=0.2$ ($T_{\mathrm{csi}}=100$~ms), where it
leads by 0.119~bit/s/Hz ($[0.099,0.139]$) with 0.12 morphs per 20 epochs.

\section{Conclusion}\label{sec:conclusion}
We formulated the delivered rate under pair-dependent FIM actuation plus CSI
reacquisition and developed a causal trigger that coordinates slow shape and RF
selection with fast digital RZF. Expressing its margin as a fraction of the
predicted rate lets one validation-selected scalar serve the whole link
budget, within 0.043~bit/s/Hz of the retrospectively best grid value at
every test point. Against a fixed-period schedule with one
validation-selected parameter, the trigger gains at every tested speed and,
after re-selecting both policies, for reacquisition times up to
100~ms, and omitting only the overhead term costs far more than the schedule's high-latency
advantage, although a validated schedule wins for slow transitions. Measured actuator dynamics, shape-calibration errors, codebook design, and
multi-epoch planning are future directions.

\balance
\bibliographystyle{IEEEtran}
\bibliography{references}

@ARTICLE{11230243,
  author={Yang, Songjie and Wan, Zihang and Ning, Boyu and Mei, Weidong and An, Jiancheng and Eldar, Yonina C. and Yuen, Chau},
  journal={IEEE Trans. Wireless Commun.},
  title={Flexible Intelligent Metasurface-Aided Wireless Communications: {Architecture} and Performance}, 
  year={2026},
  volume={25},
  number={},
  pages={6823-6836}
}

@ARTICLE{10922153,
  author={An, Jiancheng and Han, Zhu and Niyato, Dusit and Debbah, Mérouane and Yuen, Chau and Hanzo, Lajos},
  journal={IEEE Trans. Commun.}, 
  title={Flexible Intelligent Metasurfaces for Enhancing {MIMO} Communications}, 
  year={2025},
  volume={73},
  number={9},
  pages={7349-7365}
}

@ARTICLE{10850658,
  author={An, Jiancheng and Yuen, Chau and Di Renzo, Marco and Debbah, Mérouane and Poor, H. Vincent and Hanzo, Lajos},
  journal={IEEE Trans. Wireless Commun.}, 
  title={Flexible Intelligent Metasurfaces for Downlink Multiuser {MISO} Communications}, 
  year={2025},
  volume={24},
  number={4},
  pages={2940-2955}
}

@ARTICLE{11318876,
  author={Kumar, Vaibhav and Papazafeiropoulos, Anastasios and Kourtessis, Pandelis and Senior, John and Chafii, Marwa and Kaklamani, Dimitra I. and Venieris, Iakovos S.},
  journal={IEEE Wireless Commun. Lett.}, 
  title={Flexible Intelligent Metasurface for Downlink Communications Under Statistical {CSI}}, 
  year={2026},
  volume={15},
  number={},
  pages={1150-1154}
}

@ARTICLE{li2025hardware,
  author={Li, Fan and Pan, Taisong and Li, Weihan and Peng, Zujun and Guo, Dengji and Jia, Xiang and Hu, Taiqi and Wang, Lingxiao and Wang, Wei and Gao, Min and Yao, Guang and Zuo, Le and Bi, Mei and Weng, Xiaolong and Tang, Wenxuan and Lin, Yuan},
  journal={Nature Commun.}, 
  title={Flexible Intelligent Microwave Metasurface with Shape-Guided Adaptive Programming}, 
  year={2025},
  volume={16},
  number={},
  pages={3161}
}

@ARTICLE{11082461,
  author={Wang, Honghao and Wu, Qingqing and Gao, Ying and Chen, Wen and Mei, Weidong and Hu, Guojie and Xu, Lexi},
  journal={IEEE Trans. Wireless Commun.}, 
  title={Throughput Maximization for Movable Antenna Systems With Movement Delay Consideration}, 
  year={2026},
  volume={25},
  number={},
  pages={883-899}
}

@ARTICLE{11130638,
  author={Ding, Jingze and Zhou, Zijian and Zhu, Lipeng and Zhao, Yuping and Jiao, Bingli and Zhang, Rui},
  journal={IEEE Trans. Wireless Commun.}, 
  title={Energy Efficiency Maximization for Movable Antenna Communication Systems}, 
  year={2026},
  volume={25},
  number={},
  pages={2624-2638}
}

@ARTICLE{11237029,
  author={Li, Qingliang and Mei, Weidong and Zhang, Rui and Ning, Boyu},
  journal={IEEE Trans. Wireless Commun.}, 
  title={Trajectory Optimization for Minimizing Movement Delay in Movable Antenna Systems}, 
  year={2026},
  volume={25},
  number={},
  pages={6986-6999}
}

@ARTICLE{9400843,
  author={Hu, Chen and Dai, Linglong and Han, Shuangfeng and Wang, Xiaoyun},
  journal={IEEE Trans. Commun.}, 
  title={Two-Timescale Channel Estimation for Reconfigurable Intelligent Surface Aided Wireless Communications}, 
  year={2021},
  volume={69},
  number={11},
  pages={7736-7747}
}

@ARTICLE{6717211,
  author={Ayach, Omar El and Rajagopal, Sridhar and Abu-Surra, Shadi and Pi, Zhouyue and Heath, Robert W.},
  journal={IEEE Trans. Wireless Commun.}, 
  title={Spatially Sparse Precoding in Millimeter Wave {MIMO} Systems}, 
  year={2014},
  volume={13},
  number={3},
  pages={1499-1513}
}

@ARTICLE{6847111,
  author={Alkhateeb, Ahmed and El Ayach, Omar and Leus, Geert and Heath, Robert W.},
  journal={IEEE J. Sel. Topics Signal Process.}, 
  title={Channel Estimation and Hybrid Precoding for Millimeter Wave Cellular Systems}, 
  year={2014},
  volume={8},
  number={5},
  pages={831-846}
}

@book{tse2005fundamentals,
  author={D. Tse and P. Viswanath}, 
  title={Fundamentals of Wireless Communication},
  publisher={Cambridge Univ. Press}, 
  address={Cambridge, U.K.}, 
  year={2005}
}

@ARTICLE{teng2025sensing,
  author={Teng, Zihao and An, Jiancheng and Gan, Lu and Al-Dhahir, Naofal and Han, Zhu},
  journal={IEEE Trans. Veh. Technol.},
  title={Flexible Intelligent Metasurface for Enhancing Multi-Target Wireless Sensing},
  year={2025},
  volume={74},
  number={12},
  pages={19825-19830}
}

@INPROCEEDINGS{teng2026isac,
  author={Teng, Zihao and An, Jiancheng and Gan, Lu and Karagiannidis, George K. and Nallanathan, Arumugam and Al-Dhahir, Naofal},
  booktitle={Proc. IEEE Int. Conf. Commun. (ICC)},
  title={Flexible Intelligent Metasurfaces for Enhancing {MIMO} Integrated Sensing and Communications},
  year={2026},
  pages={1-6}
}
\end{document}